\documentclass[aps,twocolumn,showpacs,preprintnumbers,floats]{revtex4}\def\@cite#1#2{\textsuperscript{[{#1\if@tempswa , #2\fi}]}}
\usepackage{mathrsfs}

\usepackage{xcolor}
\usepackage{longtable,lscape}
\usepackage{savesym}
\usepackage{txfonts}
\savesymbol{iint}
\savesymbol{iiint}
\savesymbol{iiiint}
\savesymbol{idotsint}
\usepackage{amssymb}
\usepackage{amsmath}
\restoresymbol{TXF}{iint}
\restoresymbol{TXF}{iiint}
\restoresymbol{TXF}{iiiint}
\restoresymbol{TXF}{idotsint}
\usepackage{indentfirst}
\usepackage{graphicx,booktabs}
\usepackage{braket}
\usepackage{multirow}
\usepackage{color}
\usepackage{subfigure}
\usepackage{float}
\usepackage{bm}
\usepackage{epsfig}
\usepackage{booktabs}
\usepackage{tikz}
\usepackage[colorlinks, citecolor=blue,anchorcolor=red,menucolor=red, linkcolor=red,filecolor=red,urlcolor=blue,frenchlinks=red]{hyperref}
\usetikzlibrary{calc} 

\begin{document}

\title{Electronic and baryon-antibaryon decay widths of excited vector $\omega$ mesons}
	\author{ Yi-Heng Wang$^{1}$, Qi-Fang L$\ddot{\mathrm{u}}$$^{2, 3, 4}$~\footnote {E-mail:
lvqifang@hunnu.edu.cn}, Li-Ye Xiao$^{1}$~\footnote {E-mail: lyxiao@ustb.edu.cn}}
\affiliation{ 1)Institute of Theoretic
al Physics, University of Science and Technology Beijing,
Beijing 100083, China}
\affiliation{ 2) Department of Physics, Hunan Normal University, Changsha 410081, China}
\affiliation{ 3) Key Laboratory of Low-Dimensional Quantum Structures and Quantum Control of Ministry of Education, Changsha 410081, China}
\affiliation{ 4) Key Laboratory for Matter Microstructure and Function of Hunan Province,
and Hunan Research Center of the Basic Discipline for Quantum Effects and
Quantum Technologies, Hunan Normal University, Changsha 410081, China}

\begin{abstract}
We investigate the possible contributions of excited vector $\omega$ mesons to baryon-antibaryon production in \(e^+e^-\) annihilation. We calculate the masses and wave functions of the $\omega(n\,{}^3S_1)$ states with $n=3-6$ and the $\omega(n~^3D_1)$ states with $n=2-5$ in the Godfrey-Isgur relativized quark model. Using these wave functions, we calculate the electronic widths in the mock-meson approach and the partial widths for decays into baryon-antibaryon pairs in the extended quark pair creation model. The predicted electronic width is several tens of eV for $\omega(3^3S_1)$ and a few eV for each of the other states, with larger widths for the $S$-wave states than for the $D$-wave states. The $p\bar{p}$ partial width can reach 14.9 MeV for $\omega(3\,{}^3S_1)$ and is several MeV for both $\omega(2\,{}^3D_1)$ and $\omega(3\,{}^3D_1)$. The partial widths into $\Delta^{++}\bar{\Delta}^{--}$, $\Lambda^0\bar{\Lambda}^0$, and $\Sigma^+\bar{\Sigma}^-$ range from a few tens to a few hundred keV. Those into $\Sigma^{*+}\bar{\Sigma}^{(*)-}$ and $\Xi^{(*)0}\bar{\Xi}^{(*)0}$ are typically a few tens of keV and can be as small as a few tens of eV. If an unobserved $\omega$ resonance contributes to the near-threshold enhancement reported in $e^+e^-\to p\bar p$, the predicted electronic and $p\bar p$ widths favor $\omega(3\,{}^3S_1)$ among the states considered.
\end{abstract}
	\maketitle

\section{Introduction}

To better understand the strong interaction and the theoretical framework of quantum chromodynamics (QCD) is one of the most important goals in hadronic physics. Electromagnetic form factors, which parameterize the internal structure of hadrons~\cite{Cabibbo:1961sz}, serve as key observables for advancing our knowledge of QCD. In the 1960s, Cabibbo and Gatto first proposed that timelike electromagnetic form factors could be studied through the measurement of hadron pair production cross sections in electron-positron collisions($e^+e^-\rightarrow B\bar{B}$)~\cite{Cabibbo:1960zza}. This imbues the study of electron-positron annihilation processes with renewed and substantial significance.

The historically first measured process was $e^+e^-\rightarrow p\bar{p}$~\cite{Castellano:1973wh} at a center-of-mass energy of $\sqrt{s}=2.1$ GeV/c in the year 1972. In the following years a series of measurements were preformed for this process~\cite{Antonelli:1994kq,BaBar:2013ves,BaBar:2013ukx,Bardin:1994am,BESIII:2015axk,CMD-3:2015fvi,CMD-3:2018kql,BESIII:2019tgo,BESIII:2021rqk} from nearly production threshold up to energies of several GeV. Meanwhile, quite a few measurements of the $e^+e^-\rightarrow n\bar{n}$~\cite{BESIII:2021tbq,Achasov:2014ncd,Antonelli:1998fv,SND:2022wdb,BESIII:2022rrg,Achasov:2026qgc} process have also been made experimentally. For the hyperon-antihyperon pair final-state process, apart from a small number of early measurements~\cite{DM2:1990tut,BaBar:2007fsu}, a large number of experimental measurements have been carried out in recent years~\cite{Schonning:2023mge}, accumulating considerable data. The processes involved include $e^+e^-\rightarrow \Lambda\bar{\Lambda}$~\cite{Dobbs:2014ifa,BESIII:2017hyw,BESIII:2019nep,BESIII:2023ioy,BESIII:2021ccp,BESIII:2025kyg}, $e^+e^-\rightarrow \Lambda\bar{\Sigma}^0+c.c.$~\cite{BESIII:2023pfv}, $e^+e^-\rightarrow \Sigma\bar{\Sigma}$~\cite{Dobbs:2014ifa,BESIII:2020uqk,BESIII:2021rkn,BESIII:2023ynq,BESIII:2023ldb,Belle:2022dvb,BESIII:2024umc,BESIII:2013ujm}, $e^+e^-\rightarrow \Xi\bar{\Xi}$~\cite{BESIII:2013ujm,Dobbs:2014ifa,BESIII:2019cuv,Dobbs:2017hyd,BESIII:2020ktn,BESIII:2021aer,BESIII:2023rse,BESIII:2024ues}, and $e^+e^-\rightarrow \Omega\bar{\Omega}$~\cite{Dobbs:2014ifa,Dobbs:2017hyd,BESIII:2025azv,BESIII:2025fph}. Of course, certain final-state processes involving single-charm baryon-anti-single-charm baryon pairs are also involved. In 2008, the Belle experiment reported the first measurement of the process $e^+e^-\rightarrow \Lambda_c\bar{\Lambda}_c$~\cite{Belle:2008xmh}. Subsequently, the BESIII Collaboration made a more precise measurement of this process~\cite{BESIII:2017kqg,BESIII:2023rwv,BESIII:2020nme,BESIII:2025zbz,BESIII:2025srf}. Meanwhile, the BESIII Collaboration also measured processes such as $e^+e^-\rightarrow \Sigma_c\bar{\Sigma}_c$~\cite{BESIII:2025srf} and $e^+e^-\rightarrow \Lambda_c\bar{\Sigma}_c$~\cite{BESIII:2025srf}.

The growing body of data on baryon-antibaryon pair production in electron-positron annihilation provides an experimental foundation for investigating the internal interaction dynamics of baryons. Nevertheless, the unusual behavior has been observed in the near-threshold region for the processes $e^+e^-\rightarrow p\bar{p}$~\cite{BaBar:2013ves,BaBar:2013ukx,Bardin:1994am,BESIII:2015axk}, $e^+e^-\rightarrow n\bar{n}$~\cite{Achasov:2014ncd}, and $e^+e^-\rightarrow \Lambda\bar{\Lambda}$\cite{BESIII:2017hyw}. The nonvanishing cross section near threshold and the wide-range plateau have attracted considerable interest and stimulated numerous theoretical studies, including scenarios invoking $B\bar{B}$
bound states or unobserved meson resonances~\cite{El-Bennich:2008ytt,Dalkarov:2009yf,Haidenbauer:2016won,Yan:2004jg}, Coulomb final-state interactions or the quark electromagnetic interaction and the asymmetry between attractive and repulsive Coulomb factors~\cite{Haidenbauer:2006dm,Baldini:2007qg}, and final-state interactions~\cite{Dai:2017fwx}. In our previous work, we investigated the contributions of excited vector strangeonium states to the process $e^+e^-\rightarrow \Lambda\bar{\Lambda}$~\cite{Xiao:2019qhl}, and also attempted to account for the resonance structures observed near threshold in the process $e^+e^-\rightarrow \Lambda_c\bar{\Lambda}_c$~\cite{Xiao:2018iez}.

In this work, we investigate the possible contributions of excited vector $\omega$ mesons to baryon-antibaryon production in electron-positron annihilation. First, the mass spectra of $\omega(n\,{}^3S_1)$ states with $n=3-6$ and the $\omega(n~^3D_1)$ states with $n=2-5$ were calculated using the GI potential model~\cite{Godfrey:1985xj}. Using the masses and wave functions obtained from these spectra, the decay widths to baryon-antibaryon($B\bar{B}$) final states were calculated within the extended quark-pair-creation model. The corresponding decay widths to electron-positron pairs were also calculated.
 By combining the strong and electromagnetic decay information, we assess which $\omega$ excitations and baryonic channels may contribute appreciably to the measured production processes. The aim is to provide quantitative constraints on possible $\omega$-resonance contributions and to identify channels in which these contributions can be tested experimentally.

This paper is structured as follows. In Sec.II, we briefly introduce the Godfrey-Isgur relativized quark(GI) model, and calculate the masses of the studied $\omega$ mesons. Then we present the mock-meson method and give the electronic decay properties in Sec.III. The extended quark-pair creation model and results of    baryon-antibaryon decay will be studied in Sec.IV. A brief summary is given in Sec.V.

\begin{table*}[ht]
\caption{\label{Tab:MASS} The predicted masses (MeV) of the vector
$\omega$ mesons with $J^{PC}=1^{--}$ from various models. }
\begin{tabular}{ccccccccccccccc}\hline\hline
\text{State}~~~~~~&\text{This work mass}~~~~~~ &\text{RQM}~\cite{Ebert:2009ub}~~~~~~&\text{COQM}~\cite{Ishida:1986vn}~~~~~~&\text{SIE}~\cite{Anisovich:2005dt}~~~~~~&\text{SRQM}~\cite{Huang:2026hmw}
~~~~~~&\text{MGI}~\cite{Wang:2022xxi}~~~~~~&Exp.~\cite{ParticleDataGroup:2026mpi}\\
\hline
$\omega(1^3S_1)$~~~~~~~~&771~~~~~~~~&776~~~~~~~~&665~~~~~~~~&778~~~~~~~~&759.8~~~~~~~~&773.8~~&782.66$\pm$0.13\\
$\omega(2^3S_1)$~~~~~~~~&1456~~~~~~~~&1486~~~~~~~~&1520~~~~~~~~&1473~~~~~~~~&1451~~~~~~~~&1424.3~~&1410$\pm$60\\
$\omega(3^3S_1)$~~~~~~~~&1998~~~~~~~~&1921~~~~~~~~&2070~~~~~~~~&1763~~~~~~~~&1967~~~~~~~~&1906.1~~&-\\
$\omega(4^3S_1)$~~~~~~~~&2435~~~~~~~~&2195~~~~~~~~&2370~~~~~~~~&2158~~~~~~~~&2377~~~~~~~~&2259.1~~&-\\
$\omega(5^3S_1)$~~~~~~~~&2817~~~~~~~~&2491~~~~~~~~&$\cdot\cdot\cdot$~~~~~~~~&2363~~~~~~~~&2726~~~~~~~~&2542.1~~&-\\
$\omega(6^3S_1)$~~~~~~~~&3160~~~~~~~~&$\cdot\cdot\cdot$~~~~~~~~&$\cdot\cdot\cdot$~~~~~~~~&$\cdot\cdot\cdot$~~~~~~~~&3031~~~~~~~~&$\cdot\cdot\cdot$~~&-\\
$\omega(1^3D_1)$~~~~~~~~&1664~~~~~~~~&1557~~~~~~~~&1670~~~~~~~~&1701~~~~~~~~&1421~~~~~~~~&1646.2~~&1670$\pm$30\\
$\omega(2^3D_1)$~~~~~~~~&2153~~~~~~~~&1895~~~~~~~~&2220~~~~~~~~&1992~~~~~~~~&1936~~~~~~~~&2047.6~~&-\\
$\omega(3^3D_1)$~~~~~~~~&2557~~~~~~~~&2168~~~~~~~~&$\cdot\cdot\cdot$~~~~~~~~&2212~~~~~~~~&2339~~~~~~~~&2365.0~~&-\\
$\omega(4^3D_1)$~~~~~~~~&2915~~~~~~~~&$\cdot\cdot\cdot$~~~~~~~~&$\cdot\cdot\cdot$~~~~~~~~&$\cdot\cdot\cdot$~~~~~~~~&2686~~~~~~~~&2624.0~~&-\\
$\omega(5^3D_1)$~~~~~~~~&3241~~~~~~~~&$\cdot\cdot\cdot$~~~~~~~~&$\cdot\cdot\cdot$~~~~~~~~&$\cdot\cdot\cdot$~~~~~~~~&$\cdot\cdot\cdot$~~~~~~~~&$\cdot\cdot\cdot$~~&-\\
\hline\hline
\end{tabular}
\end{table*}

\section{The mass spectrum}

In this work, the GI model is employed to investigate the mass spectrum of excited $\omega$-meson states. According to the GI
model~\cite{Godfrey:1985xj}, the Hamiltonian describing the quark-antiquark interaction inside a meson can be written as
\begin{equation}
\tilde{H}= \left(\mathbf{p}^2+m_1^2\right)^{1/2}
+\left(\mathbf{p}^2+m_2^2\right)^{1/2}
+V_{\text{eff}}(\mathbf{p},\mathbf{r}).
\end{equation}
Here $m_i$ and $\mathbf{p}=\mathbf{p_1}=-\mathbf{p_2}$ are the quark's mass and momentum in
the center-of-mass frame. $V_{\text{eff}}(\mathbf{p},\mathbf{r})$ is
the potential between the quark and antiquark. This Hamiltonian contains the
short-range $\gamma^{\mu}\otimes\gamma_{\mu}$ interaction $G(Q^2)$ and the $1\otimes1$ linear confining interaction $S(Q^2)$
suggested by lattice QCD. In the nonrelativistic limit, it can
reduce to the familiar Breit-Fermi interaction
\begin{equation}
V_{\text{eff}}(\mathbf{p},\mathbf{r})={H}_{12}^{\text{conf}}+{H}_{12}^{\text{hyp}}+{H}_{12}^{\text{so}},
\end{equation}
where ${H}_{12}^{\text{conf}}$ is the spin-independent linear
confinement and Coulomb-type interaction; ${H}_{12}^{\text{hyp}}$ is
the color-hyperfine interaction and ${H}_{12}^{\text{so}}$ is the
spin-orbit interaction.

To incorporate relativistic effects, Godfrey and Isgur further
built a semiquantitative model~\cite{Godfrey:1985xj} and introduced
a smearing function for a meson $q_i\bar{q}_j$
\begin{equation}
\rho_{ij}(\mathbf{r}-\mathbf{r}') =
\frac{\sigma_{ij}^3}{\pi^{3/2}}\mathrm{e}^{-\sigma_{ij}^2(\mathbf{r}-\mathbf{r}')^2}.
\end{equation}
Then, the basic potentials $G(r)=-4\alpha(r)/3r$ and
$S(r)=br+c$ are smeared to $\tilde{G}(r)$ and $\tilde{S}(r)$ via
\begin{equation}
\tilde{f}(r) =
\int\mathrm{d}^3\mathbf{r}'\rho_{ij}(\mathbf{r}-\mathbf{r}')f(r').
\end{equation}
On the other hand, taking into account the effect by introducing momentum-dependent factors, the
Coulomb term should be modified according to~\cite{Godfrey:1985xj}
\begin{equation}
\tilde{G}(r) {\to} \left(1+\frac{p^2}{E_1E_2}\right)^{1/2}
\tilde{G}(r) \left(1+\frac{p^2}{E_1E_2}\right)^{1/2},
\end{equation}
and the contact, tensor, vector spin-orbit, and scalar spin-orbit
potentials were modified according to
\begin{equation}
\frac{\tilde{V}_{i}(r)}{m_1m_2} {\to}
\left(\frac{m_1m_2}{E_1E_2}\right)^{1/2+\epsilon_i}
\frac{\tilde{V}_{i}(r)}{m_1m_2}
\left(\frac{m_1m_2}{E_1E_2}\right)^{1/2+\epsilon_i},
\end{equation}
where $i$ corresponds to the  contact (c), tensor (t),
vector spin-orbit [so(v)], and scalar spin-orbit [so(s)].

By defining~\cite{Godfrey:1985xj}
\begin{equation}
f_{\alpha\beta}^{i}(r) =
\left(\frac{m_{\alpha}m_{\beta}}{E_{\alpha}E_{\beta}}\right)^{1/2+\epsilon_{i}}
f(r)
\left(\frac{m_{\alpha}m_{\beta}}{E_{\alpha}E_{\beta}}\right)^{1/2+\epsilon_{i}},
\end{equation}
the potential can be expressed as
\begin{equation}
V_{\text{eff}}(\mathbf{p},\mathbf{r})=\tilde{H}_{12}^{\text{conf}}+\tilde{H}_{12}^{\text{hyp}}+\tilde{H}_{12}^{\text{so}},
\end{equation}
where
\begin{equation}
\tilde{H}_{12}^{\text{conf}}=
\left(1+\frac{p^2}{E_1E_2}\right)^{1/2} \tilde{G}(r)
\left(1+\frac{p^2}{E_1E_2}\right)^{1/2} +\tilde{S}(r),
\end{equation}
\begin{equation}
\begin{split}
\tilde{H}_{12}^{\text{so}}&=
\frac{\mathbf{S}_1\cdot\mathbf{L}}{2m_1^2}\frac{1}{r}\frac{\partial\tilde{G}_{11}^{\text{so}(v)}}{\partial{r}}
+\frac{\mathbf{S}_2\cdot\mathbf{L}}{2m_2^2}\frac{1}{r}\frac{\partial\tilde{G}_{22}^{\text{so}(v)}}{\partial{r}}
+\frac{\left(\mathbf{S}_1+\mathbf{S}_2\right)\cdot\mathbf{L}}{m_1m_2} \\
&\times\frac{1}{r}\frac{\partial\tilde{G}_{12}^{\text{so}(v)}}{\partial{r}}
-\frac{\mathbf{S}_1\cdot\mathbf{L}}{2m_1^2}\frac{1}{r}\frac{\partial\tilde{S}_{11}^{\text{so}(s)}}{\partial{r}}
-\frac{\mathbf{S}_2\cdot\mathbf{L}}{2m_2^2}\frac{1}{r}\frac{\partial\tilde{S}_{22}^{\text{so}(s)}}{\partial{r}},
\end{split}\raisetag{1.2\baselineskip}
\end{equation}\vspace{-0.8\baselineskip}
and
\begin{equation}
\tilde{H}_{12}^{\text{hyp}}=
\frac{2\mathbf{S}_{i}\cdot\mathbf{S}_{j}}{3m_1m_2}\nabla^2\tilde{G}_{12}^{\text{c}}
-\left(\frac{\mathbf{S}_{1}\cdot{\hat{r}}\mathbf{S}_{2}\cdot\hat{r}-\frac{1}{3}\mathbf{S}_{1}\cdot\mathbf{S}_{2}}{m_1m_2}\right)
\left(\frac{\partial^2}{\partial{r}^2}-\frac{1}{r}\frac{\partial}{\partial{r}}\right)\tilde{G}_{12}^{\text{t}}.
\end{equation}

We adopt the same parameters as in Ref.~\cite{Godfrey:1985xj}, and diagonalize the Hamiltonian in the
fifteen Gaussian basis. We collect our calculated masses of the vector $\omega$-meson states in Table~\ref{Tab:MASS}.

\section{The electron-pair decays}
\subsection{Theoretical Framework}
The mock-meson method~\cite{Hayne:1981zy} assumes a correspondence between Lorentz-invariant amplitudes of real hadrons and those of free quarks. For the decay of the excited vector $\omega$ meson into an electron-positron pair, the corresponding amplitudes for initial $S$-wave and $D$-wave states are~\cite{Godfrey:1985xj}, respectively:
\begin{equation}
f_{\omega_S}=\left(\frac{2}{3}\right)^{1/2}M_V^{-2}\tilde{M}_V^{1/2}(2\pi)^{-3/2}\int d^3p(4\pi)^{-1/2}\Phi_V(p)\left[\frac{m_1m_2}{E_1E_2}\right]^{1/2},
\end{equation}
and
\begin{equation}
f_{\omega_D}=\left(\frac{4}{27}\right)^{1/2}M_V^{-2}\tilde{M}_V^{1/2}(2\pi)^{-3/2}\int d^3p(4\pi)^{-1/2}\Phi_V(p)\frac{m}{E}\left[1-\frac{m}{E}\right].
\end{equation}
Here, $M_V$ is the physical mass of the vector meson, $\tilde{M}_V=2\int d^3pE|\Phi_V(p)|^2$ is the mass of the corresponding mock meson (the total energy of the free quarks), and $\Phi_V(p)$ is the momentum-space radial wavefunction. $m_i$ and $E_i$ are the constituent quark masses and their dynamical energies, respectively.

Then, the electron-pair decay width is
\begin{equation}
\Gamma(\omega_{S/D}\rightarrow e^+e^-)=\frac{4\pi}{3}\alpha^2M_Vf^2_{\omega},
\end{equation}
where $\alpha=1/137$ is the fine-structure constant.

\begin{figure*}[htbp]
  \centering
  \includegraphics[width=0.9\textwidth]{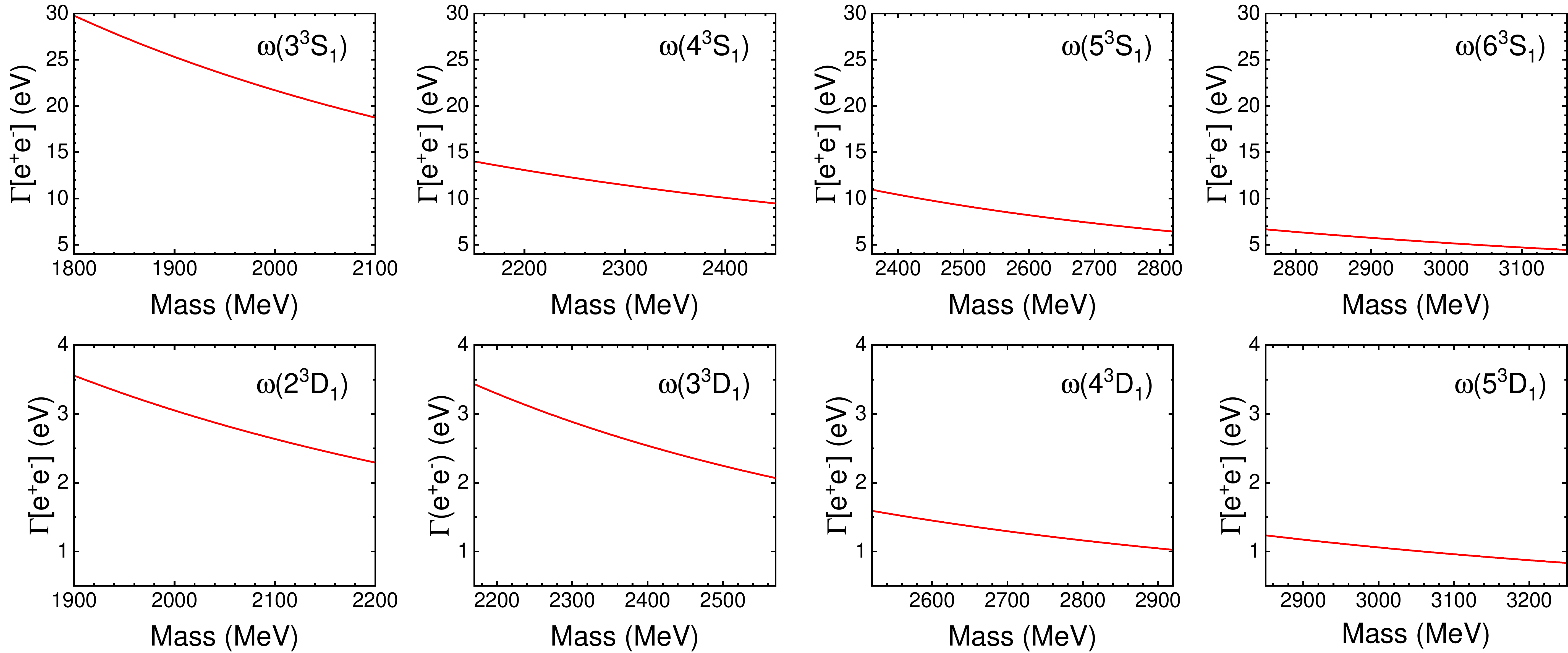}
  \caption{Variation of the electronic decay width with the mass of the $S$- and $D$-wave vector $\omega$ mesons.}
  \label{fig:ee}
\end{figure*}

\subsection{Electronic decays}

Using the calculated masses and realistic wavefunctions, we calculated the decay widths of the excited vector states $\omega(3S,4S,5S,6S)$ and $\omega(2D,3D,4D,5D)$ into the electron-positron pair final state. The results are collected in Table~\ref{Tab:e+e-widths}.

\begin{table}[ht]
\caption{\label{Tab:e+e-widths} Predicted electronic decay widths of the higher
$\omega$ mesons with $J^{PC}=1^{--}$. }
\begin{tabular}{ccccccccccccccc}\hline\hline
\text{State}~~~~~~&\text{Mass~(MeV)}~~~~~~ &$\Gamma[e^+e^-]$~(\text{eV})\\
\hline
$\omega(3^3S_1)$~~~~~~~~&1998~~~~~~~~&21.8\\
$\omega(4^3S_1)$~~~~~~~~&2435~~~~~~~~&9.6\\
$\omega(5^3S_1)$~~~~~~~~&2817~~~~~~~~&6.4\\
$\omega(6^3S_1)$~~~~~~~~&3160~~~~~~~~&4.4\\
$\omega(2^3D_1)$~~~~~~~~&2153~~~~~~~~&2.4\\
$\omega(3^3D_1)$~~~~~~~~&2557~~~~~~~~&2.1\\
$\omega(4^3D_1)$~~~~~~~~&2915~~~~~~~~&1.0\\
$\omega(5^3D_1)$~~~~~~~~&3241~~~~~~~~&0.8\\
\hline\hline
\end{tabular}
\end{table}

From the table, the partial width for the decay $\omega(3^3S_1)\rightarrow e^+e^-$ is
\begin{equation}
\Gamma[\omega(3^3S_1)\rightarrow e^+e^-]\simeq 21.8~\mathrm{eV},
\end{equation}
 the largest among the states considered in this work decaying into this channel. The electronic decay widths of the $\omega(4^3S_1)$, $\omega(5^3S_1)$, $\omega(6^3S_1)$ states are about 9.6 eV, 6.4 eV, and 4.4 eV, respectively.

 As for the $D$-wave vector $\omega$ sates, the decay width of $\omega(2^3D_1)\rightarrow e^+e^-$ is approximately
\begin{equation}
\Gamma[\omega(2^3D_1)\rightarrow e^+e^-]\simeq 2.4~\mathrm{eV},
\end{equation}
and the ratio of this value to the partial width for $\omega(3^3S_1)\rightarrow e^+e^-$ is
\begin{equation}
\frac{\Gamma[\omega(2^3D_1)\rightarrow e^+e^-]}{\Gamma[\omega(3^3S_1)\rightarrow e^+e^-]}\sim 0.11.
\end{equation}
For the other $D$-wave states, $\omega(3^3D_1)$, $\omega(4^3D_1)$, and $\omega(5^3D_1)$, the corresponding decay widths into $e^+e^-$ are 2.1 eV, 1.0 eV, and 0.8 eV, respectively.

In conclusion, the decay widths of the vector $\omega$ mesons considered in this paper into an electron-positron pair are on the order of electron volts (eV), typically a few eV. Meanwhile, the decay width of the $S$-wave vector $\omega$ meson into an electron-positron pair is larger than that of the $D$-wave vector $\omega$ meson.

In addition, considering the uncertainty in the mass calculation, we further study the electronic decay width as a function of the mass, as shown in Fig.~\ref{fig:ee}. As illustrated in the figure, the decay width of the vector omega meson into an electron-positron pair decreases as the mass increases. Over a mass range of 300-400 MeV, the partial widths of the other states vary by only a few eV, whereas that of $\omega(3^3S_1)$ varies by about ten eV.

\section{Double baryon decay mode}

\subsection{The quark pair creation model}

Strong decays of hadrons are described within the quark pair creation (QPC) model, also referred to as the $^3P_0$ model. This model was first proposed by Micu~\cite{Micu:1968mk}, Carlitz and
Kislinger~\cite{Carlitz:1970xb}, and further developed by the Orsay
group~\cite{LeYaouanc:1972vsx,LeYaouanc:1988fx,LeYaouanc:1977fsz}. In this framework, a quark-antiquark pair is created from the vacuum with the quantum numbers of the vacuum itself.
The interaction Hamiltonian for one quark pair creation is described as~\cite{Geiger:1994kr,Ackleh:1996yt,Close:2005se}
\begin{equation}
H_{q\bar{q}}=\gamma\sum_{f}2m_f\int d^3x\bar{\psi}_f\psi_f,
\end{equation}
where $\gamma$ is a dimensionless parameter describing the $q\bar{q}$ pair-production strength, $m_f$ is the constituent quark mass of flavor $f$, and $\psi_f$ is the Dirac quark field.

\begin{figure}[htbp]
  \centering
  \includegraphics[width=0.3\textwidth]{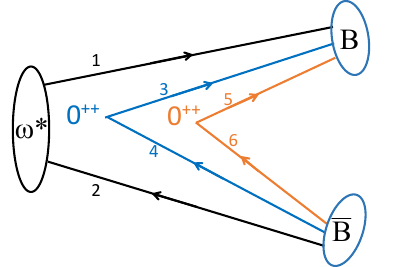}
  \caption{The $\omega$ resonances decay into baryon-antibaryon pairs($\omega^*\rightarrow B\bar{B}$).}
  \label{fig:pair-picture}
\end{figure}

In this work, we further extend the QPC model to investigate the decays of the
$\omega$ meson into baryon-antibaryon pairs. In our previous studies, the extended QPC model has been successfully applied to meson decays into baryon-antibaryon pairs~\cite{Xiao:2018iez,Xiao:2019qhl} and into three-body final states~\cite{Weng:2018ebv}. In contrast to conventional meson decays into two mesons, which proceed via the creation of a single quark-antiquark pair, the processes considered here require two quark-antiquark pairs to be created from the vacuum (as shown in Fig.~\ref{fig:pair-picture}). The helicity amplitudes $M^{M_{J_{\omega^*}}M_{J_B}M_{J_{\bar{B}}}}$ corresponding to these processes can be written as
\begin{equation}
\delta^3(\mathbf{p}_{\omega^*}-\mathbf{p}_B-\mathbf{p}_{\bar{B}})M^{M_{J_{\omega^*}}M_{J_B}M_{J_{\bar{B}}}}=\sum_k\frac{\langle B\bar{B}|H_{q\bar{q}}|k\rangle\langle k|H_{q\bar{q}}|\omega^*\rangle}{E_k-E_{\omega^*}}.  \label{Eq:helicity}
\end{equation}
Here, $\mathbf{p}_{\omega^*}$, $\mathbf{p}_B$ and $\mathbf{p}_{\bar{B}}$ are the momentum of the hadron. $E_{k(\omega^*)}$ is the energy of the intermediate (initial) state $k(\omega^*)$. For simplicity of calculation, careful attention must be paid to the $E_k-E_{\omega^*}$ energy difference---the difference between the intermediate-state and initial-state energies. At the quark level the intermediate state differs from the
initial state by two additional quarks. In combination with quark-hadron duality~\cite{Shifman:2000jv}, we take $E_k-E_{\omega^*}$ as a constant, namely $E_k-E_{\omega^*}\equiv2m_q$. Here, $m_q$ is the constituent quark mass of the created quark. Consequently, Eq.~\eqref{Eq:helicity} ban be further reduced to
\begin{equation}
\delta^3(\mathbf{p}_{\omega^*}-\mathbf{p}_B-\mathbf{p}_{\bar{B}})M^{M_{J_{\omega^*}}M_{J_B}M_{J_{\bar{B}}}}\approx\frac{\langle B\bar{B}|H_{q\bar{q}}H_{q\bar{q}}|\omega^*\rangle}{2m_q}.
\end{equation}

In the nonrelativistic limit, the transition operator for the two quark pairs creation reads
\begin{eqnarray}
T&=&\frac{9\gamma^2}{2m_{q}} \sum_{m,m'}\langle1m;1-m|00\rangle\langle1m';1-m'|00\rangle\\
\nonumber &&\int
d^3\mathbf{p}_3d^3\mathbf{p}_4d^3\mathbf{p}_5d^3\mathbf{p}_6\delta^3(\mathbf{p}_3+\mathbf{p}_4)\delta^3(\mathbf{p}_5+\mathbf{p}_6)\\
\nonumber &&\times\varphi^{34}_0\omega^{34}_0\chi^{34}_{1,-m}
\mathcal{Y}_1^m(\frac{\mathbf{p}_3-\mathbf{p}_4}{2})a^{\dagger}_{3i}b^{\dagger}_{4j}\\
\nonumber &&\times\varphi^{56}_0\omega^{56}_0\chi^{56}_{1,-m'}
\mathcal{Y}_1^{m'}(\frac{\mathbf{p}_5-\mathbf{p}_6}{2})a^{\dagger}_{5i}b^{\dagger}_{6j},
\end{eqnarray}
where $\mathbf{p}_i$ ($i$=3,~4,~5,~6) corresponds to the three-vector
momentum of the $i$th quark.
$\varphi_0=(u\bar{u}+d\bar{d}+s\bar{s})/\sqrt{3}$ stands for the
flavor function and $\omega_0=\delta_{ij}$ represents the color
singlet of the quark pairs created from vacuum. $\chi_{1,-m(m')}$
denotes the spin triplet states for the created quark pairs. The solid
harmonic polynomial
$\mathcal{Y}_1^{m(m')}(\mathbf{p})\equiv|\mathbf{p}|Y^{m(m')}_1(\theta_p,\phi_p)$
is the $P$-wave quark pairs, and $a^{\dagger}_{i}b^{\dagger}_{j}$
is the creation operator representing the quark pair creation in the
vacuum.

Finally, in the relativistic phase space the hadronic decay width $\Gamma[\omega^*\rightarrow B\bar{B}]$ reads
\begin{equation}
\Gamma[\omega^*\rightarrow B\bar{B}]=\pi^2\frac{|\mathbf{p}|}{M_{\omega^*}^2}\frac{1}{2J_{\omega^*}+1}
\sum_{M_{J_{\omega^*}},M_{J_B},M_{J_{\bar{B}}}}|\mathcal{M}^{M_{J_{\omega^*}}M_{J_B}M_{J_{\bar{B}}}}|^2.
\end{equation}
Here, $\mathbf{p}$ represents the momentum of the daughter baryon.
$M_{\omega^*}$ and $J_{\omega^*}$ are the mass and total angular quantum number of the
parent baryon $\omega^*$, respectively. In the center of mass frame of the
parent baryon $\omega^*$, $\mathbf{p}$ reads
\begin{equation}
|\mathbf{p}|=\frac{\sqrt{[M_{\omega^*}^2-(M_B-M_{\bar{B}})^2][M_{\omega^*}^2-(M_B+M_{\bar{B}})^2]}}{2M_{\omega^*}}.
\end{equation}

In the present calculation, we adopt $m_u=m_d=220$ MeV and $m_s=419$ MeV for the constituent quark masses. The masses of the baryons are taken from the Particle Data Group~\cite{ParticleDataGroup:2026mpi}. For the initial-state excited $\omega$ meson, the wave function employed is the realistic wave function obtained from the mass-spectrum calculation, while the spatial wave function of the final-state baryon is taken to be a simple harmonic-oscillator wave function. The harmonic oscillator strength for the $uu$, $dd$ and $ud$ quark pairs in the final baryons is taken as $\alpha=400$ MeV, while that for the $us$, $ds$ and $ss$ quark pairs is taken as $\alpha=420$ MeV. For the strength of the quark pair creation from the vacuum, we adopt the same value as in Refs.~\cite{Xiao:2019qhl,Godfrey:2015dva}, $\gamma=6.95$. It should be noted that the strength $\gamma$ value has a certain degree of uncertainty, and the partial decay widths are proportional to $\gamma^4$; therefore, the final result will have considerable uncertainty.

\begin{table*}[htpb]
\caption{\label{Tab:baryon-pair} The partial decay width of the higher $\omega$ meson with $J^{PC}$=$1^{--}$. The unit is MeV. }
\begin{tabular}{cccccccccccccc}\hline\hline
\text{State}
~~~~&\text{Mass}~~~~&\text{$\Gamma[{p\bar{p}}]$}~~~~&\text{$\Gamma[{\Delta^{++}\bar{\Delta}^{--}}]$}~~~~&\text{$\Gamma[{\Lambda^0\bar{\Lambda}^0}]$}
~~~~&\text{$\Gamma[{\Sigma^+\bar{\Sigma}^-}]$}~~~~&\text{$\Gamma[{\Sigma^{+\ast}\bar{\Sigma}^-}]$}~~~~&\text{$\Gamma[{\Sigma^{+\ast}\bar{\Sigma}^{-\ast}}]$}
~~~~&\text{$\Gamma[{\Xi^{-}\bar{\Xi}^{+}}]$}~~~~&\text{$\Gamma[{\Xi^{-\ast}\bar{\Xi}^+}]$}~~~~&\text{$\Gamma[{\Xi^{-\ast}\bar{\Xi}^{+\ast}}]$}\\
\hline
$\omega(3^3S_1)$&1998  &14.9 &$\cdot\cdot\cdot$ &$\cdot\cdot\cdot$ &$\cdot\cdot\cdot$ &$\cdot\cdot\cdot$   &$\cdot\cdot\cdot$   &$\cdot\cdot\cdot$   &$\cdot\cdot\cdot$   &$\cdot\cdot\cdot$\\
$\omega(4^3S_1)$&2435  &1.67 &$\cdot\cdot\cdot$ &0.04 &0.14 &$\cdot\cdot\cdot$   &$\cdot\cdot\cdot$   &$\cdot\cdot\cdot$   &$\cdot\cdot\cdot$   &$\cdot\cdot\cdot$\\
$\omega(5^3S_1)$&2817  &1.10 &0.09              &0.01 &0.01 &$5.95\times10^{-4}$ &$5.70\times10^{-4}$ &$1.08\times10^{-4}$ &$\cdot\cdot\cdot$   &$\cdot\cdot\cdot$\\
$\omega(6^3S_1)$&3160  &0.14 &0.23              &0.03 &0.03 &0.01                &0.07                &0.01                &$2.90\times10^{-3}$ &$8.24\times10^{-4}$\\
$\omega(2^3D_1)$&2153  &5.88 &$\cdot\cdot\cdot$ &$\cdot\cdot\cdot$ &$\cdot\cdot\cdot$ &$\cdot\cdot\cdot$   &$\cdot\cdot\cdot$   &$\cdot\cdot\cdot$   &$\cdot\cdot\cdot$   &$\cdot\cdot\cdot$\\
$\omega(3^3D_1)$&2557  &2.51 &0.23              &0.32 &0.13 &$\cdot\cdot\cdot$   &$\cdot\cdot\cdot$   &$\cdot\cdot\cdot$   &$\cdot\cdot\cdot$   &$\cdot\cdot\cdot$\\
$\omega(4^3D_1)$&2915  &1.18 &0.73              &0.01 &0.01 &$1.65\times10^{-3}$ &0.01                &$2.71\times10^{-3}$ &$5.76\times10^{-4}$ &$\cdot\cdot\cdot$\\
$\omega(5^3D_1)$&3241  &0.19 &0.11              &0.01 &0.01 &$2.03\times10^{-4}$ &$1.89\times10^{-3}$ &$4.75\times10^{-5}$ &$1.92\times10^{-5}$ &$5.24\times10^{-5}$\\
\hline\hline
\end{tabular}
\end{table*}

\begin{figure*}[htbp]
  \centering
  \includegraphics[width=0.9\textwidth]{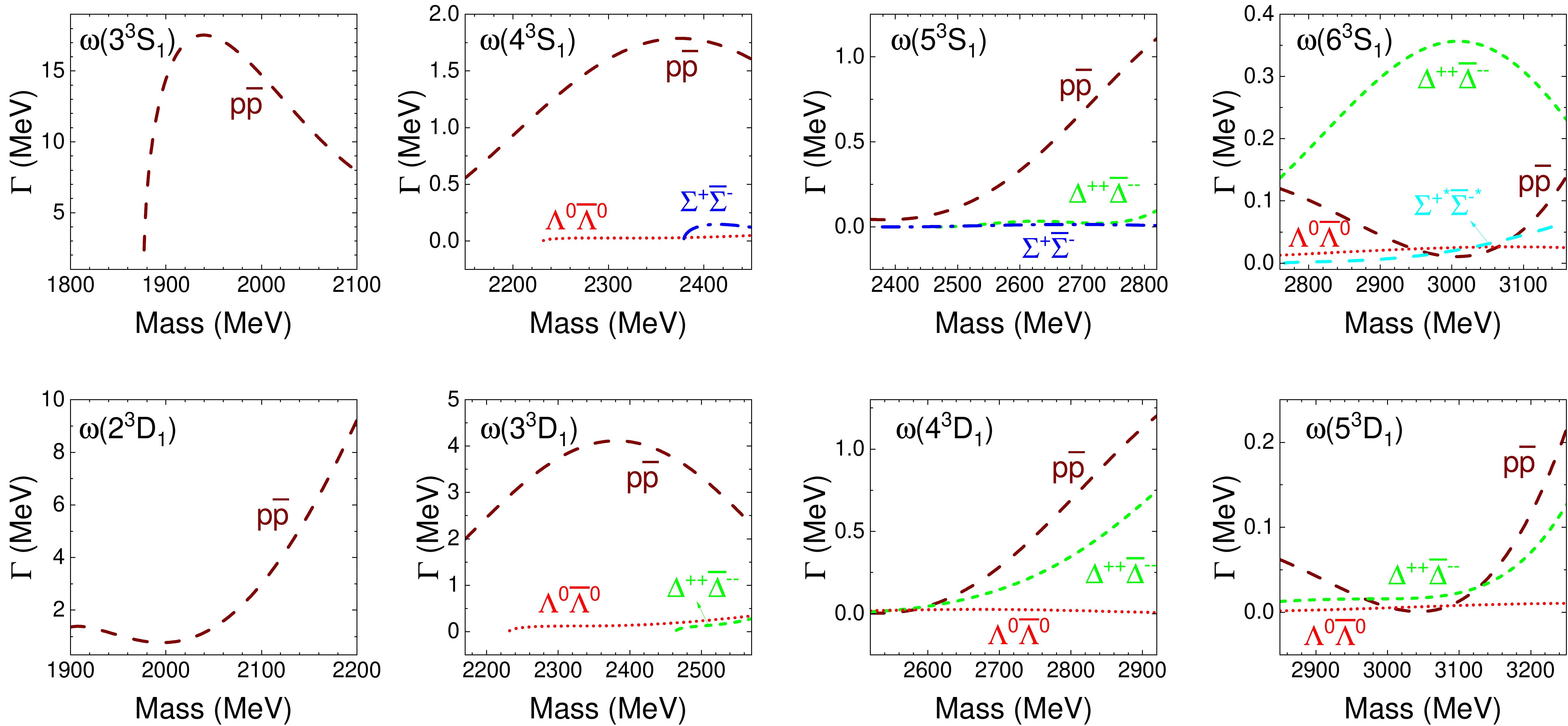}
  \caption{Variation of the partial decay widths with the mass of the $S$- and $D$-wave vector $\omega$ resonances. Some decay channels are too small to be shown in the figure.}
  \label{fig:baryon-pair}
\end{figure*}

\subsection{ Baryon-antibaryon decay modes}
With the improvement of experimental luminosity and precision, the measured data on $e^+e^-\rightarrow B\bar{B}$ have become increasingly abundant. How to understand and interpret these data presents both opportunities and challenges for theorists. Clarifying the contribution of conventional meson resonances to this process is an urgent problem that needs to be solved.

Since the widths for electron-positron pair annihilation into different isospin multiplets of the final-state baryons are consistent, we select the highest-isospin state as the representative for our calculations. Therefore, in this paper we explore the $p\bar{p}$, $\Delta^{++}\bar{\Delta}^{--}$, $\Lambda^0\bar{\Lambda}^0$, $\Sigma^{+(*)}\bar{\Sigma}^{-(*)}$, and $\Xi^{0(*)}\bar{\Xi}^{0(*)}$ decay modes for the excited vector $\omega$ mesons. According to the predicted masses listed in Table~\ref{Tab:MASS}, the masses of the states $\omega(3^3S_1)$ and $\omega(2^3D_1)$ are below the threshold of the $\Delta^{++}\bar{\Delta}^{--}$, $\Lambda^0\bar{\Lambda}^0$, $\Sigma^{+(*)}\bar{\Sigma}^{-(*)}$, and $\Xi^{0(*)}\bar{\Xi}^{0(*)}$. We therefore focus on the $p\bar{p}$ decay channel for these two states. The decay properties are shown in Table~\ref{Tab:baryon-pair}.

For the $p\bar{p}$ decay channel, it can be seen from the table that the width for $\omega(3^3S_1)\rightarrow p\bar{p}$ is found to reach
\begin{equation}
\Gamma[\omega(3^3S_1)\rightarrow p\bar{p}]\simeq14.9 \mathrm{MeV}.
\end{equation}
Although there is some uncertainty in this absolute value, such a large value suggests that the partial width for $\omega(3^3S_1)\rightarrow p\bar{p}$ is large enough. For the other two $S$-wave states $\omega(4^3S_1)$ and $\omega(5^3S_1)$, the partial widths for decay into $p\bar{p}$ are approximately 1.67 MeV and 1.10 MeV, respectively. The ratios of these values to the partial width for $\omega(3^3S_1)\rightarrow p\bar{p}$ are about
\begin{equation}
\frac{\Gamma[\omega(4^3S_1)\rightarrow p\bar{p}]}{\Gamma[\omega(3^3S_1)\rightarrow p\bar{p}]}\sim 0.11
\end{equation}
and
\begin{equation}
\frac{\Gamma[\omega(5^3S_1)\rightarrow p\bar{p}]}{\Gamma[\omega(3^3S_1)\rightarrow p\bar{p}]}\sim 0.07,
\end{equation}
respectively. Compared with the other S-wave states, $\omega(6^3S_1)$ has a relatively small partial width for decay into $p\bar{p}$, approximately 0.14 MeV.

For the $D$-wave vector $\omega$ states, the $p\bar{p}$ partial decay width of $\omega(2^3D_1)$ is also not small and can be up to
\begin{equation}
\Gamma[\omega(2^3D_1)\rightarrow p\bar{p}]\simeq5.88 \mathrm{MeV}.
\end{equation}
Combining the predicted partial decay width of $\omega(3^3S_1)$, we obtain
\begin{equation}
\frac{\Gamma[\omega(2^3D_1)\rightarrow p\bar{p}]}{\Gamma[\omega(3^3S_1)\rightarrow p\bar{p}]}\sim 0.39.
\end{equation}
As to $\omega(3^3D_1)$ and $\omega(4^3D_1)$, the $p\bar{p}$ partial decay widths are 2.51 MeV and 1.18 MeV, respectively. Then we obtain that
\begin{equation}
\frac{\Gamma[\omega(3^3D_1)\rightarrow p\bar{p}]}{\Gamma[\omega(2^3D_1)\rightarrow p\bar{p}]}\sim 0.47
\end{equation}
and
\begin{equation}
\frac{\Gamma[\omega(4^3D_1)\rightarrow p\bar{p}]}{\Gamma[\omega(2^3D_1)\rightarrow p\bar{p}]}\sim 0.20.
\end{equation}
For the $\omega(5^3D_1)$ state, the corresponding $p\bar{p}$ partial width is about 0.19 MeV,  the smallest value among the $D$-wave states considered in this work decaying into the $p\bar{p}$ channel.

According to the present experimental data, we note that the process $e^+e^-\rightarrow p\bar{p}$ shows an unusual behavior near the threshold~\cite{BaBar:2013ves,BaBar:2013ukx,Bardin:1994am,BESIII:2015axk}. Based on our calculations, there are two $\omega$ resonances  $\omega(3^3S_1)$ and $\omega(2^3D_1)$, both with masses lie near the $p\bar{p}$ threshold and $J^P=1^-$. Taking into account the coupling of these two states to the $e^+e^-$ channel and their decay into the $p\bar{p}$ channel, we conclude that if the threshold enhancement reported in the process
$e^+e^-\rightarrow p\bar{p}$ is related to an unobserved $\omega$ meson resonance then this state should most likely be $\omega(3^3S_1)$.

For the $\Delta^{++}\bar{\Delta}^{--}$ decay channel, the mass spectrum obtained from our calculations shows that the $S$-wave $\omega(3^3S_1)$ and $\omega(4^3S_1)$ states and the $D$-wave $\omega(2^3D_1)$ state lie below the threshold of this channel; therefore, we do not consider the coupling of these states to this decay channel.  For the $\omega(5^3S_1)$ state, the calculated width for its decay into the
$\Delta^{++}\bar{\Delta}^{--}$ channel is
\begin{equation}
\Gamma[\omega(5^3S_1)\rightarrow \Delta^{++}\bar{\Delta}^{--}]\simeq0.09 \mathrm{MeV}.
\end{equation}
The other $S$-wave state considered in this paper, $\omega(6^3S_1)$, has a partial width of
\begin{equation}
\Gamma[\omega(6^3S_1)\rightarrow \Delta^{++}\bar{\Delta}^{--}]\simeq0.23 \mathrm{MeV}.
\end{equation}
Therefore, the ratio of these two partial widths is
\begin{equation}
\frac{\Gamma[\omega(6^3S_1)\rightarrow \Delta^{++}\bar{\Delta}^{--}]}{\Gamma[\omega(5^3S_1)\rightarrow \Delta^{++}\bar{\Delta}^{--}]}\sim 2.56.
\end{equation}

For the $D$-wave states, the width of $\omega(3^3D_1)$ decaying into $\Delta^{++}\bar{\Delta}^{--}$ is about
\begin{equation}
\Gamma[\omega(3^3D_1)\rightarrow \Delta^{++}\bar{\Delta}^{--}]\simeq0.23 \mathrm{MeV}.
\end{equation}
Meanwhile, we note that the $\Delta^{++}\bar{\Delta}^{--}$ partial decay width of $\omega(4^3D_1)$ can reach
\begin{equation}
\Gamma[\omega(4^3D_1)\rightarrow \Delta^{++}\bar{\Delta}^{--}]\simeq0.73 \mathrm{MeV}.
\end{equation}
This considerable width indicates that this state has a high probability of being experimentally detected in the $\Delta^{++}\bar{\Delta}^{--}$ decay channel. The width of $\omega(4^3D_1)$ decaying into this channel is slightly smaller, approximately 0.11 MeV.

For the $\Lambda^0\bar{\Lambda}^0$ decay channel, similarly, since $\omega(3^3S_1)$ and $\omega(2^3D_1)$ lie below the threshold of this channel, we do not consider the coupling of these two states to this channel. Among the other $\omega$ states considered in this paper, $\omega(3^3D_1)$
has the largest partial width for decay into the $\Lambda^0\bar{\Lambda}^0$ channel, about
\begin{equation}
\Gamma[\omega(3^3D_1)\rightarrow \Lambda^0\bar{\Lambda}^0]\simeq0.32 \mathrm{MeV}.
\end{equation}
While the partial width of $\omega(4^3S_1)$ decaying into the $\Lambda^0\bar{\Lambda}^0$ is about
\begin{equation}
\Gamma[\omega(4^3S_1)\rightarrow \Lambda^0\bar{\Lambda}^0]\simeq0.04 \mathrm{MeV}.
\end{equation}
Therefore, the ratio of the partial widths of these two states decaying into $\Lambda^0\bar{\Lambda}^0$ is
\begin{equation}
\frac{\Gamma[\omega(3^3D_1)\rightarrow \Lambda^0\bar{\Lambda}^0]}{\Gamma[\omega(4^3S_1)\rightarrow \Lambda^0\bar{\Lambda}^0]}\sim 8.
\end{equation}
The widths of the remaining states into this channel are comparable to that of $\omega(4^3S_1)$, all on the order of a few hundredths of an MeV.

For the partial widths of the other decay channels, $\Sigma^{+(*)}\bar{\Sigma}^{-(*)}$ and $\Xi^{0(*)}\bar{\Xi}^{0(*)}$, the widths of the vector meson $\omega$ decaying into these channels considered in this work are roughly distributed in the range from a few hundredths of an MeV to several tens of eV. Consequently, the experimental detection of these states through these channels is rather challenging.

Similarly, to investigate the uncertainties of the predicted masses, we also plot the double baryon decay properties of the
states $\omega(3S, 4S, 5S, 6S)$ and $\omega(2D, 3D, 4D, 5D)$ as a function of the mass in Fig.~\ref{fig:baryon-pair}. The curve of the partial width versus mass is shown in the figure. As can be seen from the figure, for almost all the states considered in this paper, the partial width of the $p\bar{p}$ decay channel depends strongly on the mass. In addition, the partial width of $\omega(4^3D_1)$ decaying into $\Delta^{++}\bar{\Delta}^{--}$ is also sensitive to the mass.

\section{Summary}\label{summary}

We have studied the mass spectrum and decay properties of eight excited vector $\omega$ mesons, comprising the $n\,{}^3S_1$ states with $n=3-6$ and the $n\,{}^3D_1$ states with $n=2-5$. Using the masses and wave functions obtained from the Godfrey-Isgur relativized quark model, we calculated the electronic widths in the mock-meson approach and the baryon-antibaryon partial widths in the extended quark pair creation model. The final states considered are $p\bar p$, $\Delta^{++}\bar{\Delta}^{--}$, $\Lambda^0\bar{\Lambda}^0$, $\Sigma^{(*)+}\bar{\Sigma}^{(*)-}$, and $\Xi^{(*)0}\bar{\Xi}^{(*)0}$.

The predicted electronic widths are generally larger for the $S$-wave states than for the $D$-wave states. The $\omega(3\,{}^3S_1)$ stands out with an electronic width of several tens of eV, compared with a few eV for the remaining states. It also has the largest $p\bar p$ partial width, approximately $14.9$ MeV. Among the $D$-wave states, the $\omega(2\,{}^3D_1)$ and $\omega(3\,{}^3D_1)$ have sizable $p\bar p$ widths of $5.88$ and $2.51$ MeV, respectively. For the $\omega(2\,{}^3D_1)$, the product $\Gamma_{e^+e^-}\Gamma_{p\bar p}$ is about $1/23$ of that for the $\omega(3\,{}^3S_1)$, although this ratio is sensitive to the assumed masses. The largest widths in the $\Delta^{++}\bar{\Delta}^{--}$ and $\Lambda^0\bar{\Lambda}^0$ channels occur for $D$-wave states, reaching $0.73$ MeV for the $\omega(4\,{}^3D_1)$ and $0.32$ MeV for the $\omega(3\,{}^3D_1)$, respectively. The predicted partial widths for decays into $\Sigma^{(*)+}\bar{\Sigma}^{(*)-}$ and $\Xi^{(*)0}\bar{\Xi}^{(*)0}$ range from tens of ev to a few tens of kev.

If an unobserved $\omega$ resonance contributes to the near-threshold enhancement in $e^+e^-\to p\bar p$, the predicted electronic and $p\bar p$ widths favor the $\omega(3\,{}^3S_1)$ among the states considered. An energy scan of the $p\bar p$ cross section near threshold could test this interpretation, while measurements of the $\Delta^{++}\bar{\Delta}^{--}$ and $\Lambda^0\bar{\Lambda}^0$ channels could provide complementary tests of the predicted $D$-wave decay pattern. A natural next step is to calculate the $e^+e^-\to p\bar p$ line shape, including interference between resonant and nonresonant amplitudes, and to quantify how uncertainties in the resonance masses and model parameters affect the comparison with data.

\section*{Acknowledgements }

The authors thanks Shuai Han for an early exploratory attempt during their Master's thesis; all data and analyses were independently generated by the authors. This work is supported by the National Natural Science
Foundation of China under Grants No.12005013, Fundamental Research Funds for the Central Universities (No. FRFBRB-25-006), the Scientific Research Foundation of Hunan Provincial Education Department under Grant No.
24B0063, and the Youth Talent Support Program of Hunan Normal University under Grant No. 2024QNTJ14.

\bibliographystyle{unsrt}
\bibliography{omega2026}

@article{Cabibbo:1961sz,
    author = "Cabibbo, N. and Gatto, Raoul",
    title = "{Electron Positron Colliding Beam Experiments}",
    doi = "10.1103/PhysRev.124.1577",
    journal = "Phys. Rev.",
    volume = "124",
    pages = "1577--1595",
    year = "1961"
}

@article{Cabibbo:1960zza,
    author = "Cabibbo, N. and Gatto, R.",
    title = "{Pion Form Factors from Possible High-Energy Electron-Positron Experiments}",
    doi = "10.1103/PhysRevLett.4.313",
    journal = "Phys. Rev. Lett.",
    volume = "4",
    pages = "313--314",
    year = "1960"
}

@article{Castellano:1973wh,
    author = "Castellano, M. and Di Giugno, G. and Humphrey, J. W. and Sassi Palmieri, E. and Troise, G. and Troya, U. and Vitale, S.",
    title = "{The reaction $e^+ e^- \rightarrow p \bar{p}$ at a total energy of 2.1 gev}",
    doi = "10.1007/BF02734600",
    journal = "Nuovo Cim. A",
    volume = "14",
    pages = "1--20",
    year = "1973"
}

@article{BaBar:2013ves,
    author = "Lees, J. P. and others",
    collaboration = "BaBar",
    title = "{Study of $e^+e^- \to p \bar{p}$ via initial-state radiation at BABAR}",
    eprint = "1302.0055",
    archivePrefix = "arXiv",
    primaryClass = "hep-ex",
    reportNumber = "BABAR-PUB-12-030, SLAC-PUB-15324",
    doi = "10.1103/PhysRevD.87.092005",
    journal = "Phys. Rev. D",
    volume = "87",
    number = "9",
    pages = "092005",
    year = "2013"
}

@article{Antonelli:1994kq,
    author = "Antonelli, A. and others",
    title = "{Measurement of the electromagnetic form-factor of the proton in the timelike region}",
    reportNumber = "LNF-94-032-P",
    doi = "10.1016/0370-2693(94)90710-2",
    journal = "Phys. Lett. B",
    volume = "334",
    pages = "431--434",
    year = "1994"
}

@article{BaBar:2013ukx,
    author = "Lees, J. P. and others",
    collaboration = "BaBar",
    title = "{Measurement of the $e^+e^- \to p\bar{p}$ cross section in the energy range from 3.0 to 6.5 GeV}",
    eprint = "1308.1795",
    archivePrefix = "arXiv",
    primaryClass = "hep-ex",
    reportNumber = "BABAR-PUB-13-010, SLAC-PUB-15707, SLAC-PUB-15705",
    doi = "10.1103/PhysRevD.88.072009",
    journal = "Phys. Rev. D",
    volume = "88",
    number = "7",
    pages = "072009",
    year = "2013"
}

@article{Bardin:1994am,
    author = "Bardin, G. and others",
    title = "{Determination of the electric and magnetic form-factors of the proton in the timelike region}",
    doi = "10.1016/0550-3213(94)90052-3",
    journal = "Nucl. Phys. B",
    volume = "411",
    pages = "3--32",
    year = "1994"
}

@article{BESIII:2015axk,
    author = "Ablikim, M. and others",
    collaboration = "BESIII",
    title = "{Measurement of the proton form factor by studying $e^{+} e^{-}\rightarrow p\bar{p}$}",
    eprint = "1504.02680",
    archivePrefix = "arXiv",
    primaryClass = "hep-ex",
    doi = "10.1103/PhysRevD.91.112004",
    journal = "Phys. Rev. D",
    volume = "91",
    number = "11",
    pages = "112004",
    year = "2015"
}

@article{CMD-3:2015fvi,
    author = "Akhmetshin, R. R. and others",
    collaboration = "CMD-3",
    title = "{Study of the process $e^+e^-\to p\bar{p}$ in the c.m. energy range from threshold to 2 GeV with the CMD-3 detector}",
    eprint = "1507.08013",
    archivePrefix = "arXiv",
    primaryClass = "hep-ex",
    doi = "10.1016/j.physletb.2016.04.048",
    journal = "Phys. Lett. B",
    volume = "759",
    pages = "634--640",
    year = "2016"
}

@article{CMD-3:2018kql,
    author = "Akhmetshin, R. R. and others",
    collaboration = "CMD-3",
    title = "{Observation of a fine structure in $e^+e^- \rightarrow$ hadrons production at the nucleon-antinucleon threshold}",
    eprint = "1808.00145",
    archivePrefix = "arXiv",
    primaryClass = "hep-ex",
    doi = "10.1016/j.physletb.2019.05.032",
    journal = "Phys. Lett. B",
    volume = "794",
    pages = "64--68",
    year = "2019"
}

@article{BESIII:2019tgo,
    author = "Ablikim, M. and others",
    collaboration = "BESIII",
    title = "{Study of the process $e^+ e^- \to p \bar p$ via initial state radiation at BESIII}",
    eprint = "1902.00665",
    archivePrefix = "arXiv",
    primaryClass = "hep-ex",
    doi = "10.1103/PhysRevD.99.092002",
    journal = "Phys. Rev. D",
    volume = "99",
    number = "9",
    pages = "092002",
    year = "2019"
}

@article{BESIII:2021rqk,
    author = "Ablikim, Medina and others",
    collaboration = "BESIII",
    title = "{Measurement of proton electromagnetic form factors in the time-like region using initial state radiation at BESIII}",
    eprint = "2102.10337",
    archivePrefix = "arXiv",
    primaryClass = "hep-ex",
    doi = "10.1016/j.physletb.2021.136328",
    journal = "Phys. Lett. B",
    volume = "817",
    pages = "136328",
    year = "2021"
}

@article{BESIII:2021tbq,
    author = "Ablikim, Medina and others",
    collaboration = "BESIII",
    title = "{Oscillating features in the electromagnetic structure of the neutron}",
    eprint = "2103.12486",
    archivePrefix = "arXiv",
    primaryClass = "hep-ex",
    doi = "10.1038/s41567-021-01345-6",
    journal = "Nature Phys.",
    volume = "17",
    number = "11",
    pages = "1200--1204",
    year = "2021"
}

@article{Achasov:2014ncd,
    author = "Achasov, M. N. and others",
    title = "{Study of the process $e^+e^-\to n\bar{n}$ at the VEPP-2000 $e^+e^-$ collider with the SND detector}",
    eprint = "1410.3188",
    archivePrefix = "arXiv",
    primaryClass = "hep-ex",
    doi = "10.1103/PhysRevD.90.112007",
    journal = "Phys. Rev. D",
    volume = "90",
    number = "11",
    pages = "112007",
    year = "2014"
}

@article{Antonelli:1998fv,
    author = "Antonelli, A. and others",
    title = "{The first measurement of the neutron electromagnetic form-factors in the timelike region}",
    doi = "10.1016/S0550-3213(98)00083-2",
    journal = "Nucl. Phys. B",
    volume = "517",
    pages = "3--35",
    year = "1998"
}

@article{SND:2022wdb,
    author = "Achasov, M. N. and others",
    collaboration = "SND",
    title = "{Experimental study of the $e^+e^-\rightarrow n{\bar{n}}$ process at the VEPP-2000 $e^+e^-$ collider with the SND detector}",
    eprint = "2206.13047",
    archivePrefix = "arXiv",
    primaryClass = "hep-ex",
    doi = "10.1140/epjc/s10052-022-10696-0",
    journal = "Eur. Phys. J. C",
    volume = "82",
    number = "8",
    pages = "761",
    year = "2022"
}

@article{BESIII:2022rrg,
    author = "Ablikim, Medina and others",
    collaboration = "BESIII",
    title = "{Measurements of the Electric and Magnetic Form Factors of the Neutron for Timelike Momentum Transfer}",
    eprint = "2212.07071",
    archivePrefix = "arXiv",
    primaryClass = "hep-ex",
    doi = "10.1103/PhysRevLett.130.151905",
    journal = "Phys. Rev. Lett.",
    volume = "130",
    number = "15",
    pages = "151905",
    year = "2023"
}

@article{DM2:1990tut,
    author = "Bisello, D. and others",
    collaboration = "DM2",
    title = "{Baryon pair production in $e^+ e^-$ annihilation at $\sqrt{S}$ = 2.4-GeV}",
    reportNumber = "LAL-90-13",
    doi = "10.1007/BF01565602",
    journal = "Z. Phys. C",
    volume = "48",
    pages = "23--28",
    year = "1990"
}

@article{BaBar:2007fsu,
    author = "Aubert, Bernard and others",
    collaboration = "BaBar",
    title = "{Study of $e^{+} e^{-} \to \Lambda \bar{\Lambda}$, $\Lambda \bar{\Sigma}^0$, $\Sigma^0 \bar{\Sigma}^0$ using initial state radiation with BABAR}",
    eprint = "0709.1988",
    archivePrefix = "arXiv",
    primaryClass = "hep-ex",
    reportNumber = "SLAC-PUB-12806, BABAR-PUB-07-054",
    doi = "10.1103/PhysRevD.76.092006",
    journal = "Phys. Rev. D",
    volume = "76",
    pages = "092006",
    year = "2007"
}

@article{Schonning:2023mge,
    author = {Sch{\"o}nning, Karin and Batozskaya, Varvara and Adlarson, Patrik and Zhou, Xiaorong},
    title = "{Production and decay of polarized hyperon-antihyperon pairs*}",
    eprint = "2302.13071",
    archivePrefix = "arXiv",
    primaryClass = "hep-ph",
    doi = "10.1088/1674-1137/acc790",
    journal = "Chin. Phys. C",
    volume = "47",
    number = "5",
    pages = "052002",
    year = "2023"
}

@article{Dobbs:2014ifa,
    author = "Dobbs, S. and Tomaradze, A. and Xiao, T. and Seth, Kamal K. and Bonvicini, G.",
    title = "{First measurements of timelike form factors of the hyperons, $\Lambda^0$, $\Sigma^0$, $\Sigma^+$, $\Xi^0$, $\Xi^-$, and $\Omega^-$, and evidence of diquark correlations}",
    eprint = "1410.8356",
    archivePrefix = "arXiv",
    primaryClass = "hep-ex",
    doi = "10.1016/j.physletb.2014.10.025",
    journal = "Phys. Lett. B",
    volume = "739",
    pages = "90--94",
    year = "2014"
}

@article{BESIII:2017hyw,
    author = "Ablikim, Medina and others",
    collaboration = "BESIII",
    title = "{Observation of a cross-section enhancement near mass threshold in $e^{+}e^{-}\rightarrow\Lambda\bar{\Lambda}$}",
    eprint = "1709.10236",
    archivePrefix = "arXiv",
    primaryClass = "hep-ex",
    doi = "10.1103/PhysRevD.97.032013",
    journal = "Phys. Rev. D",
    volume = "97",
    number = "3",
    pages = "032013",
    year = "2018"
}

@article{BESIII:2019nep,
    author = "Ablikim, M. and others",
    collaboration = "BESIII",
    title = "{Complete Measurement of the $\Lambda$ Electromagnetic Form Factors}",
    eprint = "1903.09421",
    archivePrefix = "arXiv",
    primaryClass = "hep-ex",
    doi = "10.1103/PhysRevLett.123.122003",
    journal = "Phys. Rev. Lett.",
    volume = "123",
    number = "12",
    pages = "122003",
    year = "2019"
}

@article{BESIII:2023ioy,
    author = "Ablikim, M. and others",
    collaboration = "BESIII",
    title = "{Measurement of the $e^{+}e^{-}\rightarrow\Lambda\bar{\Lambda}$ cross section from threshold to 3.00 GeV using events with initial-state radiation}",
    eprint = "2303.07629",
    archivePrefix = "arXiv",
    primaryClass = "hep-ex",
    doi = "10.1103/PhysRevD.107.072005",
    journal = "Phys. Rev. D",
    volume = "107",
    number = "7",
    pages = "072005",
    year = "2023"
}

@article{BESIII:2021ccp,
    author = "Ablikim, M. and others",
    collaboration = "BESIII",
    title = "{Measurement of the cross section for $e^{+}e^{-}\rightarrow\Lambda\bar{\Lambda}$~and evidence of the decay $\psi(3770)\rightarrow\Lambda\bar\Lambda$}",
    eprint = "2108.02410",
    archivePrefix = "arXiv",
    primaryClass = "hep-ex",
    doi = "10.1103/PhysRevD.104.L091104",
    journal = "Phys. Rev. D",
    volume = "104",
    number = "9",
    pages = "L091104",
    year = "2021"
}

@article{BESIII:2025kyg,
    author = "Ablikim, Medina and others",
    collaboration = "BESIII",
    title = "{Unraveling the structure of $\Lambda$ hyperons with polarized $\Lambda\bar{\Lambda}$ pairs}",
    eprint = "2506.08072",
    archivePrefix = "arXiv",
    primaryClass = "hep-ex",
    doi = "10.1103/9f1h-fl4k",
    journal = "Phys. Rev. Lett.",
    volume = "135",
    pages = "191902",
    year = "2025"
}

@article{BESIII:2023pfv,
    author = "Ablikim, M. and others",
    collaboration = "BESIII",
    title = "{Measurement of the $e^+e^-\rightarrow\Lambda\Sigma^{-0}+c.c.$ cross sections at s from 2.3094 to 3.0800~GeV}",
    eprint = "2308.03361",
    archivePrefix = "arXiv",
    primaryClass = "hep-ex",
    doi = "10.1103/PhysRevD.109.012002",
    journal = "Phys. Rev. D",
    volume = "109",
    number = "1",
    pages = "012002",
    year = "2024"
}

@article{BESIII:2020uqk,
    author = "Ablikim, Medina and others",
    collaboration = "BESIII",
    title = "{Measurements of $\Sigma^+$ and $\Sigma^-$ time-like electromagnetic form factors for center-of-mass energies from 2.3864 to 3.0200 GeV}",
    eprint = "2009.01404",
    archivePrefix = "arXiv",
    primaryClass = "hep-ex",
    doi = "10.1016/j.physletb.2021.136110",
    journal = "Phys. Lett. B",
    volume = "814",
    pages = "136110",
    year = "2021"
}

@article{BESIII:2021rkn,
    author = "Ablikim, Medina and others",
    collaboration = "BESIII",
    title = "{Measurement of the $ {e}^{+}{e}^{-}\to {\Sigma}^{0}{\overline{\Sigma}}^{0} $ cross sections at center-of-mass energies from 2.3864 to 3.0200GeV}",
    eprint = "2110.04510",
    archivePrefix = "arXiv",
    primaryClass = "hep-ex",
    doi = "10.1016/j.physletb.2022.137187",
    journal = "Phys. Lett. B",
    volume = "831",
    pages = "137187",
    year = "2022"
}

@article{BESIII:2023ynq,
    author = "Ablikim, M. and others",
    collaboration = "BESIII",
    title = "{Determination of the $\Sigma^+$ Timelike Electromagnetic Form Factors}",
    eprint = "2307.15894",
    archivePrefix = "arXiv",
    primaryClass = "hep-ex",
    doi = "10.1103/PhysRevLett.132.081904",
    journal = "Phys. Rev. Lett.",
    volume = "132",
    number = "8",
    pages = "081904",
    year = "2024"
}

@article{BESIII:2023ldb,
    author = "Ablikim, Medina and others",
    collaboration = "BESIII",
    title = "{Measurements of {\ensuremath{\Sigma}} electromagnetic form factors in the timelike region using the untagged initial-state radiation technique}",
    eprint = "2312.12719",
    archivePrefix = "arXiv",
    primaryClass = "hep-ex",
    doi = "10.1103/PhysRevD.109.034029",
    journal = "Phys. Rev. D",
    volume = "109",
    number = "3",
    pages = "034029",
    year = "2024"
}

@article{Belle:2022dvb,
    author = "Gong, G. and others",
    collaboration = "Belle",
    title = "{Study of $ {e}^{+}{e}^{-}\to {\Sigma}^{0}{\overline{\Sigma}}^{0} $ and $\Sigma^+\bar{\Sigma}^-$ by initial state radiation method at Belle}",
    eprint = "2210.16761",
    archivePrefix = "arXiv",
    primaryClass = "hep-ex",
    reportNumber = "Belle Preprint 2022-26; KEK Preprint 2022-35; UCHEP-23-01;, Belle Preprint 2022-26; KEK Preprint 2022-35",
    doi = "10.1103/PhysRevD.107.072008",
    journal = "Phys. Rev. D",
    volume = "107",
    number = "7",
    pages = "072008",
    year = "2023"
}

@article{BESIII:2024umc,
    author = "Ablikim, Medina and others",
    collaboration = "BESIII",
    title = "{Measurement of Born cross section of $ {e}^{+}{e}^{-}\to {\Sigma}^{+}{\overline{\Sigma}}^{-} $ at center-of-mass energies between 3.510 and 4.951 GeV}",
    eprint = "2401.09468",
    archivePrefix = "arXiv",
    primaryClass = "hep-ex",
    doi = "10.1007/JHEP05(2024)022",
    journal = "JHEP",
    volume = "05",
    pages = "022",
    year = "2024"
}

@article{BESIII:2013ujm,
    author = "Ablikim, M. and others",
    collaboration = "BESIII",
    title = "{Search for Baryonic Decays of $\psi(3770)$ and $\psi(4040)$}",
    eprint = "1305.1782",
    archivePrefix = "arXiv",
    primaryClass = "hep-ex",
    doi = "10.1103/PhysRevD.87.112011",
    journal = "Phys. Rev. D",
    volume = "87",
    number = "11",
    pages = "112011",
    year = "2013"
}

@article{BESIII:2019cuv,
    author = "Ablikim, Medina and others",
    collaboration = "BESIII",
    title = "{Measurement of the cross section for $e^{+}e^{-}\rightarrow\Xi^{-}\bar\Xi^{+}$ and observation of an excited $\Xi$ baryon}",
    eprint = "1910.04921",
    archivePrefix = "arXiv",
    primaryClass = "hep-ex",
    doi = "10.1103/PhysRevLett.124.032002",
    journal = "Phys. Rev. Lett.",
    volume = "124",
    number = "3",
    pages = "032002",
    year = "2020"
}

@article{Dobbs:2017hyd,
    author = "Dobbs, S. and Seth, Kamal K. and Tomaradze, A. and Xiao, T. and Bonvicini, G.",
    title = "{Hyperon Form Factors {\&} Diquark Correlations}",
    eprint = "1708.09377",
    archivePrefix = "arXiv",
    primaryClass = "hep-ex",
    doi = "10.1103/PhysRevD.96.092004",
    journal = "Phys. Rev. D",
    volume = "96",
    number = "9",
    pages = "092004",
    year = "2017"
}

@article{BESIII:2020ktn,
    author = "Ablikim, Medina and others",
    collaboration = "BESIII",
    title = "{Measurement of cross section for $e^+e^-\to\Xi^-\bar{\Xi}^+$ near threshold at BESIII}",
    eprint = "2010.08320",
    archivePrefix = "arXiv",
    primaryClass = "hep-ex",
    doi = "10.1103/PhysRevD.103.012005",
    journal = "Phys. Rev. D",
    volume = "103",
    number = "1",
    pages = "012005",
    year = "2021"
}

@article{BESIII:2021aer,
    author = "Ablikim, Medina and others",
    collaboration = "BESIII",
    title = "{Measurement of cross section for $e^{+}e^{-}\rightarrow\Xi^{0}\bar{\Xi}^{0}$ near threshold}",
    eprint = "2105.14657",
    archivePrefix = "arXiv",
    primaryClass = "hep-ex",
    doi = "10.1016/j.physletb.2021.136557",
    journal = "Phys. Lett. B",
    volume = "820",
    pages = "136557",
    year = "2021"
}

@article{BESIII:2023rse,
    author = "Ablikim, Medina and others",
    collaboration = "BESIII",
    title = "{Measurement of the cross section of $ {e}^{+}{e}^{-}\to {\Xi}^{-}{\overline{\Xi}}^{+} $ at center-of-mass energies between 3.510 and 4.843 GeV}",
    eprint = "2309.04215",
    archivePrefix = "arXiv",
    primaryClass = "hep-ex",
    doi = "10.1007/JHEP11(2023)228",
    journal = "JHEP",
    volume = "11",
    pages = "228",
    year = "2023"
}

@article{BESIII:2024ues,
    author = "Ablikim, Medina and others",
    collaboration = "BESIII",
    title = "{Measurement of Born cross sections of $ {e}^{+}{e}^{-}\to {\Xi}^0{\overline{\Xi}}^0 $ and search for charmonium(-like) states at $ \sqrt{s} $ = 3.51{\textendash}4.95 GeV}",
    eprint = "2409.00427",
    archivePrefix = "arXiv",
    primaryClass = "hep-ex",
    doi = "10.1007/JHEP11(2024)062",
    journal = "JHEP",
    volume = "11",
    pages = "062",
    year = "2024"
}

@article{BESIII:2025azv,
    author = "Ablikim, Medina and others",
    collaboration = "BESIII",
    title = "{Observation of resonant contribution to the $e^+e^-\to \Omega^{-}\bar{\Omega}^{+}$ around 4.2{\textasciitilde}GeV and evidence of $\psi(3770)\to \Omega^{-}\bar{\Omega}^{+}$}",
   journal = "arXiv preprint",
    volume = "arXiv:2505.03180",
    year = "2025"
}

@article{Achasov:2026qgc,
    author = "Achasov, M. N. and others",
    title = "{Measurement of the neutron timelike electric and magnetic form factor~ratio at the VEPP-2000 \(e^{+}e^{-}\) collider}",
    eprint = "2601.19185",
    archivePrefix = "arXiv",
    primaryClass = "hep-ex",
    doi = "10.1103/ynkd-4jzy",
    journal = "Phys. Rev. D",
    volume = "113",
    number = "7",
    pages = "072004",
    year = "2026"
}

@article{BESIII:2025fph,
    author = "Ablikim, Medina and others",
    collaboration = "BESIII",
    title = "{Measurement of Born Cross Sections and Effective Form Factors of $e^+e^-\to \Omega^{-}\bar{\Omega}^{+}$ from$\sqrt{s}$ = 3.7 to 4.7 GeV}",
    journal = "arXiv preprint",
    volume = "arXiv:2508.01359",
    year = "2025"
}

@article{Belle:2008xmh,
    author = "Pakhlova, G. and others",
    collaboration = "Belle",
    title = "{Observation of a near-threshold enhancement in the $e^+e^- \rightarrow \Lambda_c^+ \Lambda_c^-$ cross section using initial-state radiation}",
    eprint = "0807.4458",
    archivePrefix = "arXiv",
    primaryClass = "hep-ex",
    doi = "10.1103/PhysRevLett.101.172001",
    journal = "Phys. Rev. Lett.",
    volume = "101",
    pages = "172001",
    year = "2008"
}

@article{BESIII:2017kqg,
    author = "Ablikim, Medina and others",
    collaboration = "BESIII",
    title = "{Precision measurement of the $e^{+}e^{-}~\rightarrow~\Lambda_{c}^{+} \bar{\Lambda}_{c}^{-}$ cross section near threshold}",
    eprint = "1710.00150",
    archivePrefix = "arXiv",
    primaryClass = "hep-ex",
    doi = "10.1103/PhysRevLett.120.132001",
    journal = "Phys. Rev. Lett.",
    volume = "120",
    number = "13",
    pages = "132001",
    year = "2018"
}

@article{BESIII:2023rwv,
    author = "Ablikim, Medina and others",
    collaboration = "BESIII",
    title = "{Measurement of Energy-Dependent Pair-Production Cross Section and Electromagnetic Form Factors of a Charmed Baryon}",
    eprint = "2307.07316",
    archivePrefix = "arXiv",
    primaryClass = "hep-ex",
    doi = "10.1103/PhysRevLett.131.191901",
    journal = "Phys. Rev. Lett.",
    volume = "131",
    number = "19",
    pages = "191901",
    year = "2023"
}

@article{BESIII:2020nme,
    author = "Ablikim, M. and others",
    collaboration = "BESIII",
    title = "{Future Physics Programme of BESIII}",
    eprint = "1912.05983",
    archivePrefix = "arXiv",
    primaryClass = "hep-ex",
    reportNumber = "HEP-Physics-Report-BESIII-2019-12-13",
    doi = "10.1088/1674-1137/44/4/040001",
    journal = "Chin. Phys. C",
    volume = "44",
    number = "4",
    pages = "040001",
    year = "2020"
}

@article{BESIII:2025zbz,
    author = "Ablikim, Medina and others",
    collaboration = "BESIII",
    title = "{Production and Decay Dynamics of the Charmed Baryon $\Lambda_c^+$ in $e^+e^-$ Annihilations near Threshold}",
    eprint = "2508.11400",
    archivePrefix = "arXiv",
    primaryClass = "hep-ex",
    doi = "10.1103/5v2c-55m1",
    journal = "Phys. Rev. X",
    volume = "16",
    pages = "031058",
    year = "2026"
}

@article{BESIII:2025srf,
    author = "Ablikim, M. and others",
    collaboration = "BESIII",
    title = "{Measurements of the cross sections of $e^+e^-\rightarrow\Sigma_c\bar{\Sigma}_c$ and $\Lambda_c^+\bar{\Sigma}_c^-$ near kinematic thresholds}",
    eprint = "2508.16871",
    archivePrefix = "arXiv",
    primaryClass = "hep-ex",
    doi = "10.1103/bjr6-rrdc",
    journal = "Phys. Rev. D",
    volume = "112",
    number = "9",
    pages = "092017",
    year = "2025"
}

@article{El-Bennich:2008ytt,
    author = "El-Bennich, B. and Lacombe, M. and Loiseau, B. and Wycech, S.",
    title = "{Paris N anti-N potential constrained by recent antiprotonic-atom data and antineutron-proton total cross sections}",
    eprint = "0807.4454",
    archivePrefix = "arXiv",
    primaryClass = "nucl-th",
    reportNumber = "LPNHE-2008-03",
    doi = "10.1103/PhysRevC.79.054001",
    journal = "Phys. Rev. C",
    volume = "79",
    pages = "054001",
    year = "2009"
}

@article{Dalkarov:2009yf,
    author = "Dalkarov, O. D. and Khakhulin, P. A. and Voronin, A. Yu.",
    title = "{On the electromagnetic form factors of hadrons in the time-like region near threshold}",
    eprint = "0906.0266",
    archivePrefix = "arXiv",
    primaryClass = "nucl-th",
    doi = "10.1016/j.nuclphysa.2009.11.015",
    journal = "Nucl. Phys. A",
    volume = "833",
    pages = "104--118",
    year = "2010"
}

@article{Haidenbauer:2006dm,
    author = "Haidenbauer, J. and Hammer, H. -W. and Meissner, Ulf-G. and Sibirtsev, A.",
    title = "{On the strong energy dependence of the $e^+ e^-\rightarrow p\bar{p}$ amplitude near threshold}",
    eprint = "hep-ph/0606064",
    archivePrefix = "arXiv",
    reportNumber = "FZJ-IKP-TH-2006-15, HISKP-TH-06-14",
    doi = "10.1016/j.physletb.2006.10.016",
    journal = "Phys. Lett. B",
    volume = "643",
    pages = "29--32",
    year = "2006"
}

@article{Baldini:2007qg,
    author = "Baldini, Rinaldo and Pacetti, Simone and Zallo, Adriano and Zichichi, Antonino",
    title = "{Unexpected features of $e^+ e^-\rightarrow p\bar{p}$ and $e^+ e^-\rightarrow \Lambda\bar{\Lambda}$ cross sections near threshold}",
    eprint = "0711.1725",
    archivePrefix = "arXiv",
    primaryClass = "hep-ph",
    doi = "10.1140/epja/i2008-10716-1",
    journal = "Eur. Phys. J. A",
    volume = "39",
    pages = "315--321",
    year = "2009"
}

@article{Dai:2017fwx,
    author = "Dai, Ling-Yun and Haidenbauer, Johann and Mei{\ss}ner, Ulf G.",
    title = "{Re-examining the $X(4630)$ resonance in the reaction $e^+e^-\rightarrow \Lambda^+_c\bar\Lambda^-_c$}",
    eprint = "1710.03142",
    archivePrefix = "arXiv",
    primaryClass = "hep-ph",
    doi = "10.1103/PhysRevD.96.116001",
    journal = "Phys. Rev. D",
    volume = "96",
    number = "11",
    pages = "116001",
    year = "2017"
}

@article{Haidenbauer:2016won,
    author = "Haidenbauer, J. and Mei{\ss}ner, U. G.",
    title = "{The electromagnetic form factors of the $\Lambda$ in the timelike region}",
    eprint = "1608.02766",
    archivePrefix = "arXiv",
    primaryClass = "nucl-th",
    doi = "10.1016/j.physletb.2016.08.067",
    journal = "Phys. Lett. B",
    volume = "761",
    pages = "456--461",
    year = "2016"
}

@article{Yan:2004jg,
    author = "Yan, Y. and Kobdaj, C. and Suebka, P. and Zheng, Y. M. and Faessler, Amand and Gutsche, Th. and Lyubovitskij, V. E.",
    title = "{Electron-positron annihilation into hadron-antihadron pairs}",
    eprint = "hep-ph/0409051",
    archivePrefix = "arXiv",
    doi = "10.1103/PhysRevC.71.025204",
    journal = "Phys. Rev. C",
    volume = "71",
    pages = "025204",
    year = "2005"
}

@article{Xiao:2019qhl,
    author = "Xiao, Li-Ye and Weng, Xin-Zhen and Zhong, Xian-Hui and Zhu, Shi-Lin",
    title = "{A possible explanation of the threshold enhancement in the process $e^+e^-\rightarrow \Lambda\bar{\Lambda}$}",
    eprint = "1904.06616",
    archivePrefix = "arXiv",
    primaryClass = "hep-ph",
    doi = "10.1088/1674-1137/43/11/113105",
    journal = "Chin. Phys. C",
    volume = "43",
    number = "11",
    pages = "113105",
    year = "2019"
}

@article{Xiao:2018iez,
    author = {Xiao, Li-Ye and Weng, Xin-Zhen and L{\"u}, Qi-Fang and Zhong, Xian-Hui and Zhu, Shi-Lin},
    title = "{A new decay mode of higher charmonium}",
    eprint = "1805.07096",
    archivePrefix = "arXiv",
    primaryClass = "hep-ph",
    doi = "10.1140/epjc/s10052-018-6087-3",
    journal = "Eur. Phys. J. C",
    volume = "78",
    number = "7",
    pages = "605",
    year = "2018"
}

@article{Godfrey:1985xj,
    author = "Godfrey, S. and Isgur, Nathan",
    title = "{Mesons in a Relativized Quark Model with Chromodynamics}",
    doi = "10.1103/PhysRevD.32.189",
    journal = "Phys. Rev. D",
    volume = "32",
    pages = "189--231",
    year = "1985"
}

@article{Ebert:2009ub,
    author = "Ebert, D. and Faustov, R. N. and Galkin, V. O.",
    title = "{Mass spectra and Regge trajectories of light mesons in the relativistic quark model}",
    eprint = "0903.5183",
    archivePrefix = "arXiv",
    primaryClass = "hep-ph",
    reportNumber = "HU-EP-09-14",
    doi = "10.1103/PhysRevD.79.114029",
    journal = "Phys. Rev. D",
    volume = "79",
    pages = "114029",
    year = "2009"
}

@article{Ishida:1986vn,
    author = "Ishida, Shin and Yamada, Kenji",
    title = "{Light Quark Meson Spectrum in the Covariant Oscillator Quark Model With One Gluon Exchange Effects}",
    reportNumber = "NUP-A-86-6",
    doi = "10.1103/PhysRevD.35.265",
    journal = "Phys. Rev. D",
    volume = "35",
    pages = "265",
    year = "1987"
}

@article{Anisovich:2005dt,
    author = "Anisovich, V. V. and Dakhno, L. G. and Matveev, M. A. and Nikonov, V. A. and Sarantsev, A. V.",
    title = "{Quark-antiquark states and their radiative transitions in terms of the spectral integral equation. III. Light mesons}",
    eprint = "hep-ph/0511109",
    archivePrefix = "arXiv",
    doi = "10.1134/S1063778807030040",
    journal = "Phys. Atom. Nucl.",
    volume = "70",
    pages = "450--477",
    year = "2007"
}

@article{Huang:2026hmw,
    author = "Huang, Zhe-Qi and Huang, Lei and Zhang, Xiao-Lei and Ge, Xin-Lei and Chen, Hao and Pang, Cheng-Qun",
    title = "{Meson spectra in a screened relativized quark model}",
    journal = "arXiv preprint",
    volume = "arXiv:2611.05440",
    year = "2026"
}

@article{Wang:2022xxi,
    author = "Wang, Ya-Rong and Li, Ting-Yan and Fang, Zheng-Yuan and Chen, Hao and Pang, Cheng-Qun",
    title = "{Study of the {\ensuremath{\omega}} and {\ensuremath{\omega}}3, {\ensuremath{\rho}} and {\ensuremath{\rho}}3, and the newly observed {\ensuremath{\omega}}-like state X(2220)}",
    eprint = "2208.10329",
    archivePrefix = "arXiv",
    primaryClass = "hep-ph",
    doi = "10.1103/PhysRevD.106.114024",
    journal = "Phys. Rev. D",
    volume = "106",
    number = "11",
    pages = "114024",
    year = "2022"
}

@article{ParticleDataGroup:2026mpi,
    author = "Takahashi, F. and others",
    collaboration = "Particle Data Group",
    title = "{Review of Particle Physics}",
    doi = "10.1142/s0217751x26300115",
    journal = "Int. J. Mod. Phys. A",
    volume = "41",
    number = "22",
    pages = "2630011",
    year = "2026"
}

@article{Hayne:1981zy,
    author = "Hayne, Cameron and Isgur, Nathan",
    title = "{Beyond the Wave Function at the Origin: Some Momentum Dependent Effects in the Nonrelativistic Quark Model}",
    reportNumber = "Print-81-0529 (TORONTO)",
    doi = "10.1103/PhysRevD.25.1944",
    journal = "Phys. Rev. D",
    volume = "25",
    pages = "1944",
    year = "1982"
}

@article{Micu:1968mk,
    author = "Micu, L.",
    title = "{Decay rates of meson resonances in a quark model}",
    doi = "10.1016/0550-3213(69)90039-X",
    journal = "Nucl. Phys. B",
    volume = "10",
    pages = "521--526",
    year = "1969"
}

@article{Carlitz:1970xb,
    author = "Carlitz, Robert D. and Kislinger, M.",
    title = "{Regge amplitude arising from su(6)w vertices}",
    doi = "10.1103/PhysRevD.2.336",
    journal = "Phys. Rev. D",
    volume = "2",
    pages = "336--342",
    year = "1970"
}

@article{LeYaouanc:1972vsx,
    author = "Le Yaouanc, A. and Oliver, L. and Pene, O. and Raynal, J. C.",
    title = "{Naive quark pair creation model of strong interaction vertices}",
    doi = "10.1103/PhysRevD.8.2223",
    journal = "Phys. Rev. D",
    volume = "8",
    pages = "2223--2234",
    year = "1973"
}

@book{LeYaouanc:1988fx,
    author = "Le Yaouanc, A. and Oliver, L. and Pene, O. and Raynal, J. C.",
    title = "{HADRON TRANSITIONS IN THE QUARK MODEL}",
    year = "1988"
}

@article{LeYaouanc:1977fsz,
    author = "Le Yaouanc, A. and Oliver, L. and Pene, O. and Raynal, J. -C.",
    title = "{Strong Decays of psi-prime-prime (4.028) as a Radial Excitation of Charmonium}",
    reportNumber = "LPTHE 77/25",
    doi = "10.1016/0370-2693(77)90250-7",
    journal = "Phys. Lett. B",
    volume = "71",
    pages = "397--399",
    year = "1977"
}

@article{Weng:2018ebv,
    author = "Weng, Xin-Zhen and Xiao, Li-Ye and Deng, Wei-Zhen and Chen, Xiao-Lin and Zhu, Shi-Lin",
    title = "{Three body open flavor decays of higher charmonium and bottomonium}",
    eprint = "1811.09002",
    archivePrefix = "arXiv",
    primaryClass = "hep-ph",
    doi = "10.1103/PhysRevD.99.094001",
    journal = "Phys. Rev. D",
    volume = "99",
    number = "9",
    pages = "094001",
    year = "2019"
}

@article{Geiger:1994kr,
    author = "Geiger, Paul and Swanson, Eric S.",
    title = "{Distinguishing among strong decay models}",
    eprint = "hep-ph/9405238",
    archivePrefix = "arXiv",
    reportNumber = "MIT-CTP-2295, CMU-HEP-94-15, DOE-ER-40682-69",
    doi = "10.1103/PhysRevD.50.6855",
    journal = "Phys. Rev. D",
    volume = "50",
    pages = "6855--6862",
    year = "1994"
}

@article{Ackleh:1996yt,
    author = "Ackleh, E. S. and Barnes, Ted and Swanson, E. S.",
    title = "{On the mechanism of open flavor strong decays}",
    eprint = "hep-ph/9604355",
    archivePrefix = "arXiv",
    reportNumber = "ORNL-CTP-96-03",
    doi = "10.1103/PhysRevD.54.6811",
    journal = "Phys. Rev. D",
    volume = "54",
    pages = "6811--6829",
    year = "1996"
}

@article{Close:2005se,
    author = "Close, F. E. and Swanson, E. S.",
    title = "{Dynamics and decay of heavy-light hadrons}",
    eprint = "hep-ph/0505206",
    archivePrefix = "arXiv",
    doi = "10.1103/PhysRevD.72.094004",
    journal = "Phys. Rev. D",
    volume = "72",
    pages = "094004",
    year = "2005"
}

@inproceedings{Shifman:2000jv,
    author = "Shifman, Mikhail A.",
    title = "{Quark hadron duality}",
    booktitle = "{8th International Symposium on Heavy Flavor Physics}",
    eprint = "hep-ph/0009131",
    archivePrefix = "arXiv",
    reportNumber = "TPI-MINN-00-44, UMN-TH-1920-00",
    doi = "10.1142/9789812810458_0032",
    publisher = "World Scientific",
    address = "Singapore",
    volume = "3",
    pages = "1447--1494",
    month = "7",
    year = "2000"
}

@article{Godfrey:2015dva,
    author = "Godfrey, Stephen and Moats, Kenneth",
    title = "{Properties of Excited Charm and Charm-Strange Mesons}",
    eprint = "1510.08305",
    archivePrefix = "arXiv",
    primaryClass = "hep-ph",
    doi = "10.1103/PhysRevD.93.034035",
    journal = "Phys. Rev. D",
    volume = "93",
    number = "3",
    pages = "034035",
    year = "2016"
}

\end{document}